\documentclass[prd,aps,twocolumn,nofootinbib]{revtex4}

\usepackage[utf8]{inputenc}
\usepackage{float}
\def\gr{$\gamma$-ray}
\usepackage{graphicx}
\usepackage{color}
\usepackage{hyperref}
\usepackage{xcolor}
\usepackage{amsmath}
\usepackage{multirow}
\usepackage{array}
\hypersetup{
    colorlinks,
    linkcolor={red!80!black},
    citecolor={blue!80!black},
    urlcolor={green!50!black}
}

\def\d{{\mathrm d}}

\def\e{{\mathrm e}}

\def\R{{\mathcal R}}

\def\theta{\vartheta}
\def\eps{\varepsilon}

\renewcommand{\vec}[1]{\boldsymbol{#1}}
\def\be{\begin{equation}}
\def\ee{\end{equation}}
\def\ba{\begin{eqnarray}}
\def\ea{\end{eqnarray}}
\def\nn{\nonumber}

\def\lsim{\raise0.3ex\hbox{$\;<$\kern-0.75em\raise-1.1ex\hbox{$\sim\;$}}}
\def\gsim{\raise0.3ex\hbox{$\;>$\kern-0.75em\raise-1.1ex\hbox{$\sim\;$}}}

\begin{document}

\title{Diffuse Galactic gamma-ray and neutrino emission in a model with 
slow cosmic-ray diffusion in the Galactic disk 
}

\author{  Z.F.~Zhu$^1$, S.~Koldobskiy$^{2}$,  M.~Kachelrie\ss$^{3}$, A.~Neronov$^{1,4}$  and D.~Semikoz$^{1}$}
\affiliation{$^1$Université de Paris Cite, CNRS, Astroparticule et Cosmologie, F-75013 Paris, France}
\affiliation{$^{2}$Sodankyl\"a Geophysical Observatory and Space Physics and Astronomy Research Unit, University of Oulu, 90014 Oulu, Finland}
\affiliation{$^3$Institutt for fysikk, NTNU, N-7491 Trondheim, Norway}
\affiliation{$^4$Laboratory of Astrophysics, Ecole Polytechnique Federale de Lausanne, CH-1015 Lausanne, Switzerland}

\begin{abstract}
The spectral features in the primary and secondary cosmic ray (CR) fluxes can be associated to individual sources of source groups in a model in which CRs diffuse slowly through the Galactic disk. Within this model, local CR measurements do not represent the average Galactic CR spectrum properties and hence cannot be used directly for the modeling of the diffuse Galactic gamma-ray and neutrino emission. 
We explore constraints on the average spectra of CR nuclei and electrons in the Galactic disk imposed by  gamma-ray and neutrino data and find that the data are broadly consistent with a simple model of an average Galactic CR population characterized by a broken power-law rigidity spectrum with the slope $\Gamma_1\simeq 2.63\pm 0.02$ up to the break rigidity $\R_{br}\simeq (0.13\pm0.03)$\,PV, and a softer high-rigidity slope $\Gamma_2\simeq3.09 \pm 0.12$. Gamma-ray and neutrino data also indicate that the average  electron flux in the disk extends to a higher energy ($\simeq 10$\,TeV) compared to the local electron spectrum.
 \end{abstract}

\date{\today}

\maketitle

%%%%%%%%%%%%%%%%%%%%%%%%%%%%%%%%%%%%%%%%%%%%%
\section{Introduction}

Balloon~\cite{Ahn:2010gv}, satellite~\cite{Adriani:2011cu,Aguilar:2015ooa,Aguilar:2015ctt,Atkin:2018wsp,DAMPE:2019gys,DAMPE:2023pjt,DAMPE:2025opn,CALET:2022vro} and ground-based~\cite{Apel2013,Aartsen2019,LHAASO_allparticle,LHAASO:2025byy,LHAASO:2025mlf,data_LHAASO:2024} measurements of cosmic ray (CR) flux components reveal complex spectral features with varying spectral slopes of different elements and spectral breaks at multiple energies. It is not clear apriori if these features are inherent to the average Galactic CR spectrum or if they are peculiarities of the CR flux at the location of the Solar system in the Milky Way. 
Some of these spectral features may be related to changes in the propagation of CRs~\cite{Peleteiro:2024mxm,Blasi:2012yr,Aloisio:2013tda,Evoli:2018nmb},  while others may signal the presence of multiple contributions to the overall CR flux from different source populations or individual nearby sources~\cite{Erlykin:1997bs,Zatsepin:2006ci,Kachelriess:2015oua,Thoudam:2016syr,Kachelriess:2018ser,Bouyahiaoui:2018lew}. Breaks or cut-offs at a fixed rigidity may signal the injection time of a specific source, or the maximal acceleration rigidity of certain source classes.  

The idea that the local CR flux may be dominated by few individual sources has been recently explored in Refs.~\cite{prl,secondaries}.  There it was shown that the CR data can be well described in a model which combines, at least locally,  slow diffusion of CRs in a thin Galactic disk with a scale height around hundred(s) parsec and faster anisotropic diffusion of CRs through the kiloparsec-scale height Galactic halo. This model is motivated by recent observations of slow diffusion of particles around sources inside the Galactic disk~\cite{2009ApJ...707L.179F,2024ApJ...974..246A,HESS:2023sbf,Lopez-Coto:2017pbk} and of an anisotropic spread of particles around sources in the halo~\cite{LHAASO:2025fxd}. In this model, the number of sources contributing to the local CR flux in the energy range above TeV is of order one and hence local measurements of the CR spectra at these energies cannot be considered as representative of the average CR spectra across the Galactic disk. 

Existing CR data sample only the local CR spectrum, $I_{\rm loc}(\R)$, and the distinction between propagation effects and the peculiarities of individual sources or source groups is difficult. The only way to infer the overall properties of Galactic CRs is to use gamma-ray and neutrino observations. The modeling of the diffuse gamma-ray flux has traditionally been based on numerical propagation models like GALPROP~\cite{Porter:2021tlr} and DRAGON~\cite{Evoli:2016xgn} or semi-analytical models~\cite{Lipari:2018gzn,Vecchiotti:2023ill,Prevotat:2024ynu, Prevotat:2025ktr,Castro:2025wgf,Lipari:2026kpk}, assuming in both approaches a factorisation of the CR flux, $I(\R,\vec x)=f(\vec x)I_{\rm loc}(\R)$. Combined with a CR injection profile $f({\vec x})$ based on pulsar or supernova remnants (SNR) catalogues, this approach has reproduced overall well the Fermi-LAT data~\cite{Ackermann:2014usa}, but had problems to describe the varying slope of the gamma-ray spectrum in the inner and outer Galaxy. This problem can potentially be addressed by dropping the assumption of factorization of $I(\R,{\bf x})$, i.e.\ assuming a spatially dependent CR spectrum, as, e.g., in the models of Ref.~\cite{Gaggero:2014xla} in which the spatial variations of the CR spectrum are assumed to be caused by changes in the energy dependence of the CR diffusion coefficient. The modeling of the combined Fermi-LAT and LHAASO~\cite{LHAASO:2023gne,LHAASO:2024lnz} data on diffuse emission over the broad energy range from sub-GeV to PeV energies indicates that the locally measured CR spectrum is not a good proxy for the Galactic average spectrum: Fits to the data reveal an excess in the diffuse flux at intermediate energies around $\sim$\,TeV and a deficit in the energy range above 100\,TeV~\cite{Prevotat:2024ynu,Prevotat:2025ktr}. Moreover, the assumption that the average Galactic CR spectrum has 
sharp features is conceptually difficult to explain: sharp features in the CR spectra should be washed-out averaging over the Galactic population of sources, if they are not identical~\cite{Lipari:2026kpk}.

The general framework for the modeling of the diffuse Galactic \gr\ and neutrino emission can also be applied to the CR propagation model of Refs.~\cite{prl,secondaries} with slow diffusion in the Galactic disk. Even though the number of sources contributing to the locally measured CR flux may be small, the diffuse gamma-ray and neutrino emissions from large sky regions are still composed of the contributions from a large number of sources along the line-of-sight in the direction of the region. In this sense, the \gr\ and neutrino data still provide information on properties of the CR spectrum averaged over large spatial regions.  In what follows, we consider the diffuse Galactic emission of gamma-rays and neutrinos  in the context of the slow-diffusion model. We show that the observational data are consistent with this model, and explore the constraints on the properties of the Galactic CR population that can be derived from multi-messenger data within this framework.

%%%%%%%%%%%%%%%%%%%%%%%%%%%%%%%%%%%%%%%%%%%%%%%%
\section{Spectral-spatial CR model}
\label{sec:CR_model}

A complete model of Galactic CRs should describe the four-dimensional (three spatial dimensions and energy) distribution of CRs  in the Galaxy as a function of time. Such a model is only partially constrained by observational data which consist of local measurements of spectra and anisotropies of the CR flux components and of measurements of the diffuse gamma-ray and neutrino flux from the Galaxy, at a single instant. The complexity of the model is conventionally reduced by assuming that the CR distribution reaches the steady-state regime and that one can therefore neglect the possible time dependence of the  CR flux. This approximation works well at low energies in the conventional model of fast isotropic diffusion of CRs in the Galactic halo. In such a setting, the escape time  of CRs from the Galaxy is long and the large number of contributing sources drives the fluctuations in the CR flux due to recent local sources to zero. In the model of Refs.~\cite{prl,secondaries} with slow diffusion in the Galactic disk, this approximation fails in the case of the locally measured CR flux, to which only order-of-ten sources contribute and hence the flux is affected by the distance and age of these sources. 

\begin{figure}
  \centering
  \includegraphics[width=0.95\linewidth]{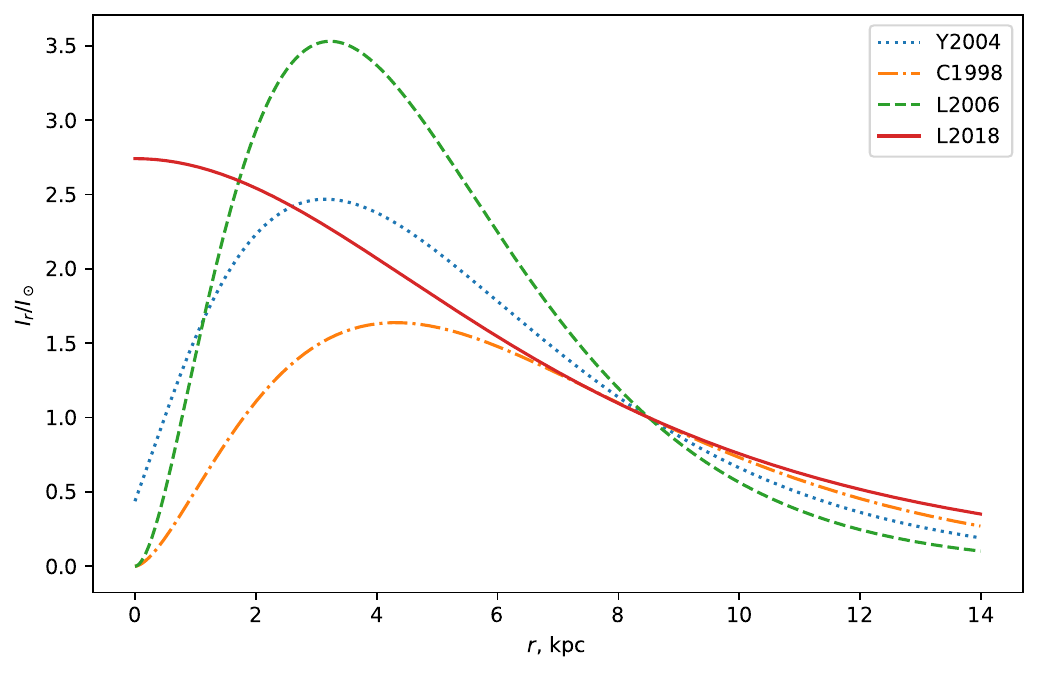}
\includegraphics[width=\linewidth]{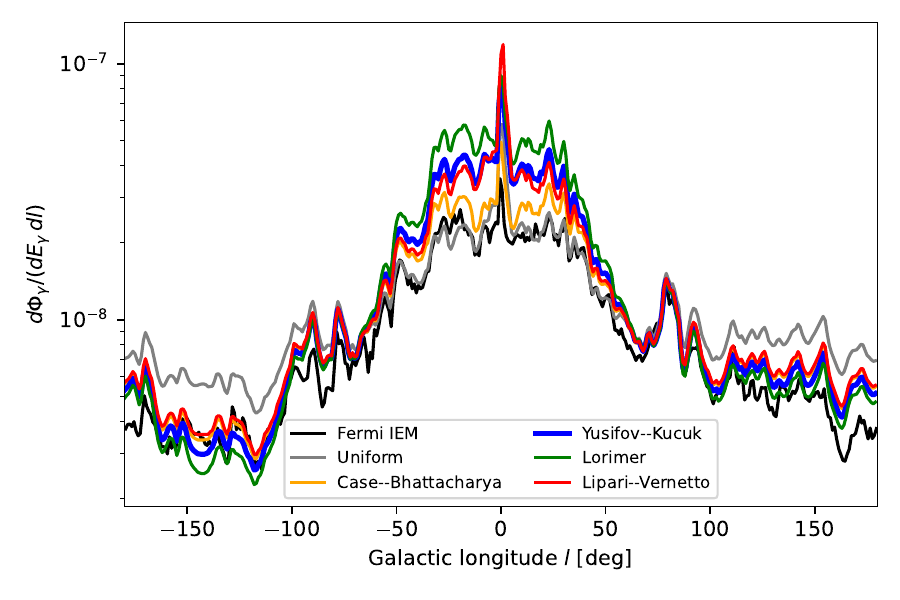}
  \caption{Top: Templates for the radial CR distributions $f_{i}(\rho)$,  normalized at the Solar radius. Bottom: Comparison of the gamma-ray flux as a function of Galactic longitude for different radial CR distributions with the Fermi-LAT template for the Galactic gamma-ray flux at 12\,GeV.}
  \label{fig:CRdist}
\end{figure}

In Ref.~\cite{prl}, several sources responsible for the local CR flux were proposed, matching the age and distance of known local events producing CRs with features observed in the CR spectral components. 
These events were connected in Ref.~\cite{prl} with local supernovae, and thus measurements of the local CR spectrum provide information on the properties of this local CR source population. 
The same source population is also injecting CRs everywhere in the Galactic disk, at a rate scaling with the star-formation rate that peaks in a ring of radius $\simeq 4$\,kpc around the Galactic center~\cite{Elia_2022}. To explore different possibilities for the spatial variability of the CR source distribution, we consider four radial distribution of CR sources suggested in the literature, shown in Fig.~\ref{fig:CRdist}. The model
C1998~\cite{Case:1998qg} is a fit to the distribution of supernova remnants, while Y2004~\cite{Yusifov:2004fr} and
L2006~\cite{Lorimer:2006qs} are based on the distributions of pulsars. Finally, L2018~\cite{Lipari:2018gzn} is a phenomenological parametrisation
of the CR distribution. The top panel of Fig.~\ref{fig:CRdist} shows the radial profiles $f_i(\rho)$ for the four models considered in our analysis. The bottom panel of this figure shows the modelled gamma-ray flux as a function of Galactic latitude for the four models versus Fermi-LAT data. One can notice that differences up to a factor of $\simeq 3$ may arise in the ratio of the flux in the inner and outer Galaxy as result of the variations in the radial CR density profile.

We assume that individual supernova remnants inject CR nuclei with an average power-law injection spectrum with the slope $\Gamma_s$ and a high-rigidity cut-off $\R_s$ that may be in the PV range. The superposition of spectra with different cut-off rigidities produces a broken power-law spectrum, with a break at a "typical" cut-off rigidity $\R_{br}\sim \langle {\cal R}_s\rangle$ (averaging is over the source population). The spectrum is softened by energy-dependent escape below the break, down to $\Gamma_1=\Gamma_s+\delta$, where $\delta$ is the slope of the rigidity dependence of CR escape time, $t_{esc}\propto {\cal R}^{-\delta}$. Above the break, the spectral slope is   and $\Gamma_2$. The average CR rigidity spectrum is thus
\be
I(\mathcal{R}) \propto
\mathcal{R}^{-\Gamma_{\rm 1}}
\left[
1+\left(\frac{\mathcal{R}}{\mathcal{R}_{br}}\right)^{1/s}
\right]^{-s\left(\Gamma_{2}-\Gamma_{1}\right)} ,
\ee
where $s$ is the smoothing parameter of the break. 

The same sources that inject CR nuclei also inject electrons with a similar spectrum, but with  a $\kappa_e\sim 10^{-2}$  lower  normalization. We assume that the electron spectrum is softened by inverse Compton and synchrotron energy loss down to $\Gamma_s+1$ in the energy range above 10\,GeV. Even though the local CR electron flux measurements reveal a suppression of the electron flux above $\simeq 1$\,TeV \cite{HESS_electron,DAMPE:2017fbg,CALET_electron}, this suppression is determined by the time since the last injection by a nearby source~\cite{prl} and is thus not representative for the average electron spectrum.

Overall, we consider a set of spatial-spectral models for the Galactic CR population
\be \label{sumI}
I_i(\R,\rho,z) = n(z) f_{i}(\rho)I(\R) ,
\ee
determined by their radial profile $f_i(\rho)$, the vertical profile $n(z)$ and the CR spectrum $I(\R)$.
In the two-zone diffusion model of Ref.~\cite{prl}, the vertical CR density profile in the 
disk for a delta-function like CR injection at $z=0$ is given by
\be \label{linear}
 n(z)= n_0 \left[ 1- \frac{z}{h+(H-h)D_d/D_h} \right],
\ee
where $h$ and $H$ are the extensions of the disk and halo, with diffusion coefficient $D_d$ and
$D_h$ respectively. In the case of an extended, homogeneous  CR injection until $|z|<z_0\leq h$,
the vertical CR profile is 
\be \label{quadratic}
 n(z)=  n_0   \left[ 1-z^2/z_0^2  \right] + n_1,
\ee
where $n_1=n(z_0)$ should be matched to the linear density behaviour~(Eq. \ref{linear})
outside the source region found above.

The CR distribution described above  is simpler than typical GALPROP or DRAGON models based on a detailed shape of CR spectrum derived from local CR flux measurements.  It is also a simplification compared to the semi-analytical factorized model of Ref.~\cite{Lipari:2018gzn}, because of its simpler assumptions about the average Galactic CR spectrum. While this simple model is certainly a toy model that lacks details, it avoids to include details that are not inherent to the average Galactic CR population within the two-zone diffusion model described in Refs.~\cite{prl,secondaries}.

%%%%%%%%%%%%%%%%%%%%%%%%%%%%%%%%%%%%%%%%%%%%%%%%%%%%%%%%%%%%%%%%%%%%%%%%%%%%%%%%
\section{Diffuse gamma-ray and neutrino emission}
\label{sec:diffus}

%%%%%%%%%%%%%%%%%%%%%%%%%%%%%%%%%%%%%%%%%%%%%%%%%%%%%%%%%%%%%%%%%%%%%%%%%%%%%%%%

The spectral-spatial models introduced in the previous section can be tested against gamma-ray and neutrino data: they predict different patterns of diffuse emission as a function of sky coordinates $(l,b)$ and energy $E$. In this section we present the calculation of these diffuse fluxes.

For the calculation of the hadronic contribution to the diffuse Galactic gamma-ray and neutrino emission  we use 
the {\tt AAfrag} package~\cite{Kachelriess:2019ifk,Koldobskiy:2021nld} that
provides the production cross sections of secondaries in 
nuclear collisions. 
Since the relative abundances of different nuclei in the global
CR flux differ from the local ones, we use instead only proton-proton interactions
together with a nuclear enhancement factor $\eps_{\rm nuc}$~\cite{Gaisser:1990vg}.
This factor is in general energy dependent~\cite{Kachelriess:2014mga} and, in case of 
the local CR spectrum, $\eps_{\rm nuc}$ rises from 1.7 at 1\,GeV to 2.1 at 100\,GeV before 
decreasing back towards 1.2. We keep therefore $\eps_{\rm nuc}$ as a free parameter, 
and check a posteriori if the required value to reproduce the observed diffuse gamma-ray 
flux is sensible.
For proton energies below 4\,GeV, we adopt the cross-section model from Ref~\cite{Kamae:2006bf} as incorporated in \cite{Koldobskiy:2021nld}. 
The gamma-ray flux $I_\gamma=\d N/(\d\!A\:\d t\:\d\Omega\:\d\!E)$ 
is given by the line-of-sight integral
\begin{align}  \label{Igam}
  I_\gamma(E,l,b) & =  \int_0^\infty \!\!\d s\,
  n_{\rm gas}(\vec x) \e^{-\tau(\vec x,E)}\nn\\
 &  \int_E^\infty \!\!\d E' \: \frac{\d\sigma^{pp\to X\gamma}(E',E)}{\d E}
    I(E',\vec x) ,
\end{align}
where $s$ is the distance from the Sun in the direction $(l,b)$ using  Galactic
coordinates, and $\d\sigma^{pp\to X\gamma}(E',E)/\d E$ is the
differential cross section to produce photons with energy $E$ in 
proton-proton scattering. For gamma-ray absorption, we use the model for photon fields from Ref.~\cite{Vernetto2016}.

For the gas distribution $n_{\rm gas}(\vec x)$ in the Galactic disk,
we use the three-dimensional model for atomic hydrogen HI and carbon-monoxid CO from 
Ref.~\cite{2025A&A...693A.139S}. 

\begin{figure}
    \centering
    \includegraphics[width=0.9\linewidth]{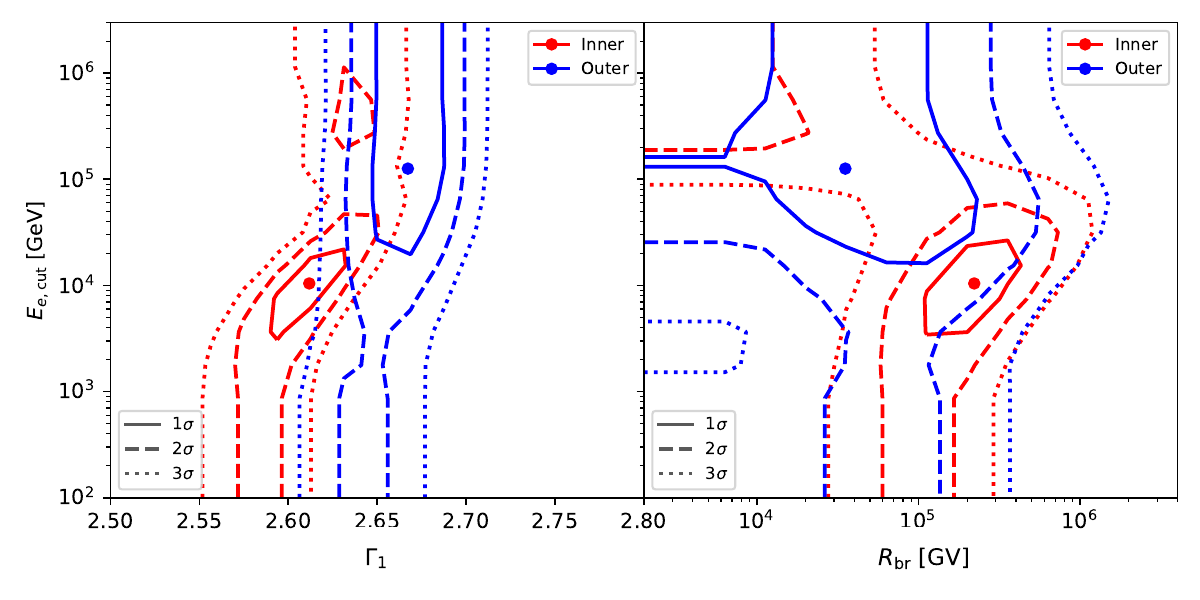}
    \caption{Error contours of the electron cutoff energy $E_{e,cut}$ versus the injection index $\Gamma_{1}$ and the proton knee break rigidity ${\cal R}_{br}$.}
    
    % \textcolor{red}{Change notations in the figure: proton break is ${\cal R}_{br}$, spectral index $\Gamma_1$ is capital letter and without $p$}.
    \label{fig:error_contour}
\end{figure}

Electrons provide a contribution to the diffuse \gr\ emission through Bremsstrahlung and inverse Compton scattering.  For the calculation of the gamma-ray emissivity from inverse Compton scattering, we use the standard
equations from Ref.~\cite{Blumenthal:1970gc}, while we use as the photon backgrounds the CMB, the EBL 
and starlight from Refs.~\cite{Celli_2017,Vernetto2016}.
For the calculation of Bremsstrahlung emission, we use the expressions from Ref.~\cite{Blumenthal:1970gc} and the gas density from Ref.~\cite{2025A&A...693A.139S} similarly to the hadronic component.
In Fig.~\ref{fig:error_contour}, we  show the 1 and 2--sigma confidence level contours for the
values of the electron cutoff energy versus the injection index and the proton break rigidity.
One can see that although the data favour an electron cut-off at $E_e\simeq 10$~TeV, the cutoff energy is not well constrained by the data. Considering this limitation, 
we fix the electron cutoff energy in the following fits to the best-fit value in the inner galaxy, 10\,TeV.

We use {\tt AAfrag}~\cite{Kachelriess:2019ifk,Koldobskiy:2021nld} also for the calculation of the diffuse neutrino flux,  based on the same
line-of-sight integral~(\ref{Igam}), exchanging the cross sections and
setting $\tau=0$. Taking into account the effect of neutrino oscillations,
the neutrino flavours are approximately equally distributed and we show
therefore only the all-flavour neutrino fluxes.

The observed gamma-ray flux consists of the contributions of resolved  sources, the diffuse
flux from interactions of CR nuclei and electrons, and the extragalactic gamma-ray background. The diffuse flux has been reported by LHAASO in a masked sky region. We assume that the fraction of the diffuse flux in this region, compared to the total unmasked sky, can be estimated by integrating the Planck dust template map used in the LHAASO analysis~\cite{Planck:2016frx,LHAASO:2024lnz} over the masked and unmasked regions. 
We calculate the correction factor from the ratio of the integrated dust template over the unmasked and masked regions, 
and apply it to the measured masked diffuse flux to estimate the unmasked diffuse emission. 

We extract the cumulative resolved source flux from the Fermi-LAT source 
catalog~\cite{Fermi-LAT:2019yla} to find the source flux contribution to the total flux in the energy range below 1~TeV. The first source catalog of LHAASO \cite{LHAASO:2023rpg} was produced before the analysis of the diffuse emission and fitting of the \gr\ flux from the Galactic plane region for the catalog analysis was designed to redistribute the flux among detected sources. In this way, the sum of the catalog source fluxes is close to the total flux from the region. Given this limitation, we adopt a different estimate for the cumulative flux of isolated sources in LHAASO energy range. We define the  source contribution  by subtracting the estimated unmasked diffuse flux from the measured total flux. We verify that the isolated source flux defined in this way is consistent with the cumulative resolved source flux in Fermi-LAT in the energy range where Fermi-LAT and LHAASO data overlap.

%%%%%%%%%%%%%%%%%%%%%%%%%%%%%%%%%%%%

%%%%%%%%%%%%%%%%%%%%%%%%%%%%%%%%%%%%%%%%%%%%%%%%%%%%%%%%%%%%%%%%%%%%%%%%%%%%%%%
\section{Results}
\label{sec:results}

%%%%%%%%%%%%%%%%%%%%%%%%%%%%%%%%%%%%%%%%%%%%%%%
\begin{figure}
\includegraphics[width=\linewidth]{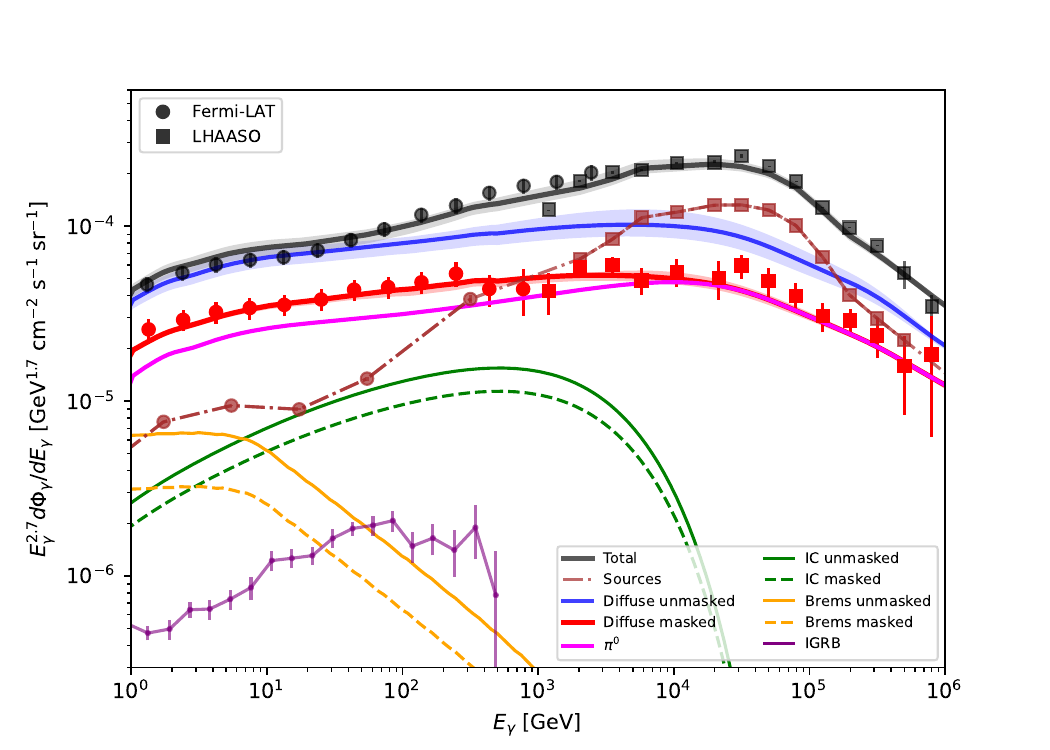}
\includegraphics[width=\linewidth]{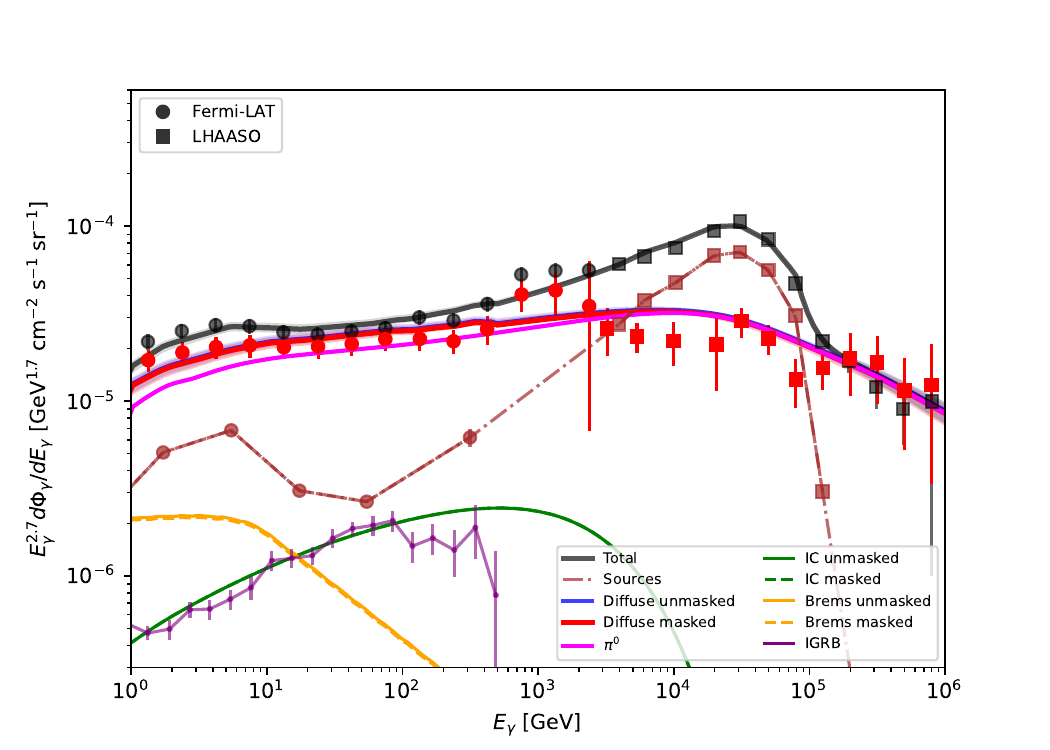}
    \caption{The gamma-ray flux in the inner (top) and outer (bottom) Galaxy  measured by LHAASO and Fermi-LAT compared to the predictions of our model for the total gamma-ray flux (gray data points) and the diffuse flux with the LHAASO mask (red data points). Violet data points show isotropic diffuse gamma-ray background. Brown points with lines show the total flux of Fermi-LAT catalog sources (brown circles) and estimated isolated source flux in LHAASO (brown squares). Red and blue lines with uncertainty bands show the total diffuse emission flux in regions with and without the LHAASO mask. The green line shows inverse Compton emission, yellow line is for Bremsstrahlung from electrons (dashed lines are for the masked regions, solid lines for unmasked).}
    \label{fig:gamma}
\end{figure}
%%%%%%%%%%%%%%%%%%%%%%%%%%%%%%%%%%%%%%%%%%%%%%%%%%%%%%%%%%%%%%%%%%%%%%%%%%%%%%%

Fig.~\ref{fig:gamma} shows the joint fit results of our model for the \gr\ emission for the inner and outer  Galactic plane regions,  $15^\circ<l<125^\circ$, $|b|<5^\circ$ and $125^\circ<l<235^\circ$, $|b|<5^\circ$.
In all cases, we used Eqs.~(\ref{linear}) and (\ref{quadratic}) for the vertical CR density with the values $D_h/D_d=100$ for the ratio of the diffusion coefficients, and $h=150$\,pc and $H=3$\,kpc for the vertical extension of the disc and halo, respectively. 

%%%%%%%%%%%%%%%%%%%%%%%%%%%%%%%%%%%%
\begin{figure}
    \includegraphics[width=\linewidth]{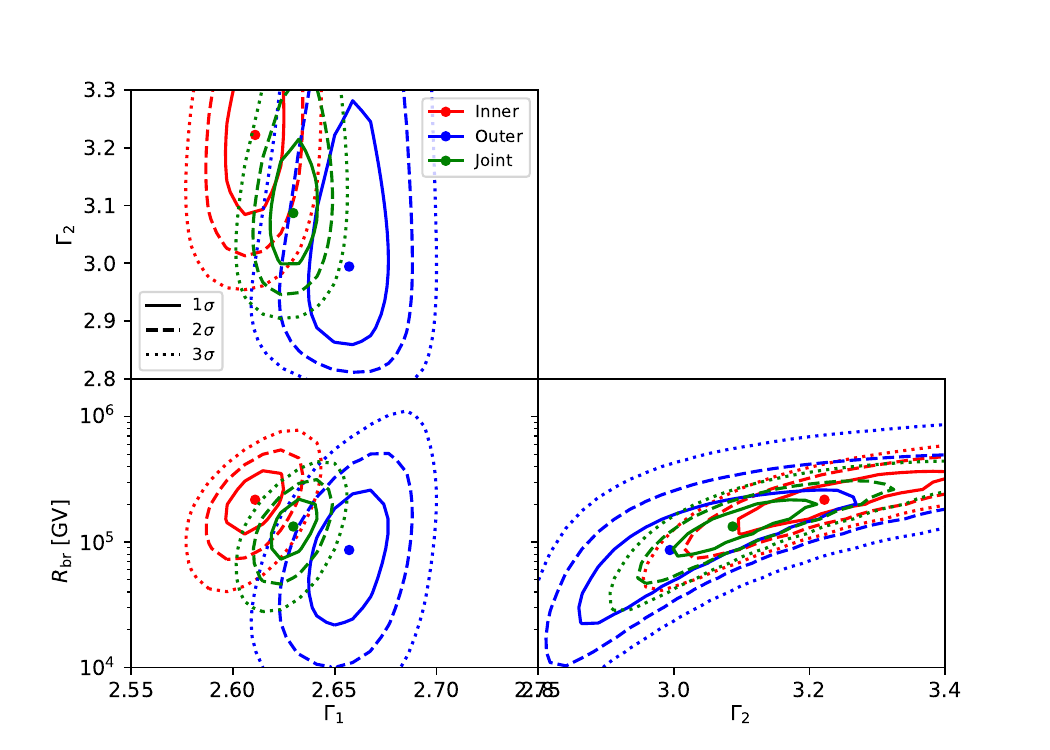}
    \caption{Error contours of the proton injection index $\Gamma_{1}$, proton break index $\Gamma_{2}$ and proton break rigidity $\R_{br}$.}
    
    % \textcolor{red}{Change notations in axis labels: proton break is ${\cal R}_{br}$, spectral indices are $\Gamma_1, \Gamma_2$.}
    \label{fig:error_contour_full}
\end{figure}
%%%%%%%%%%%%%%%%%%%%%%%%%%%%%%%%

Fig. \ref{fig:error_contour_full} shows the uncertainties of parameters of the average CR spectrum derived from fitting the masked diffuse \gr\ emission spectrum. The average slopes of the proton spectrum are $\Gamma_1=2.63\pm 0.02$ and $\Gamma_2=3.09\pm 0.12$, changing at the break rigidity $\R_p=(0.13\pm 0.03)$\,PV and the smoothing parameter $s = 0.10$ which hits the lower boundary.  The $\chi^2$ of the fit is 87.7 for 76 degrees of freedom.  The best-fit model for the joint fitting of the inner and outer Galaxy corresponds to the radial CR profile of Y2004~\cite{Yusifov:2004fr}. 

\begin{figure}
    \includegraphics[width=\linewidth]{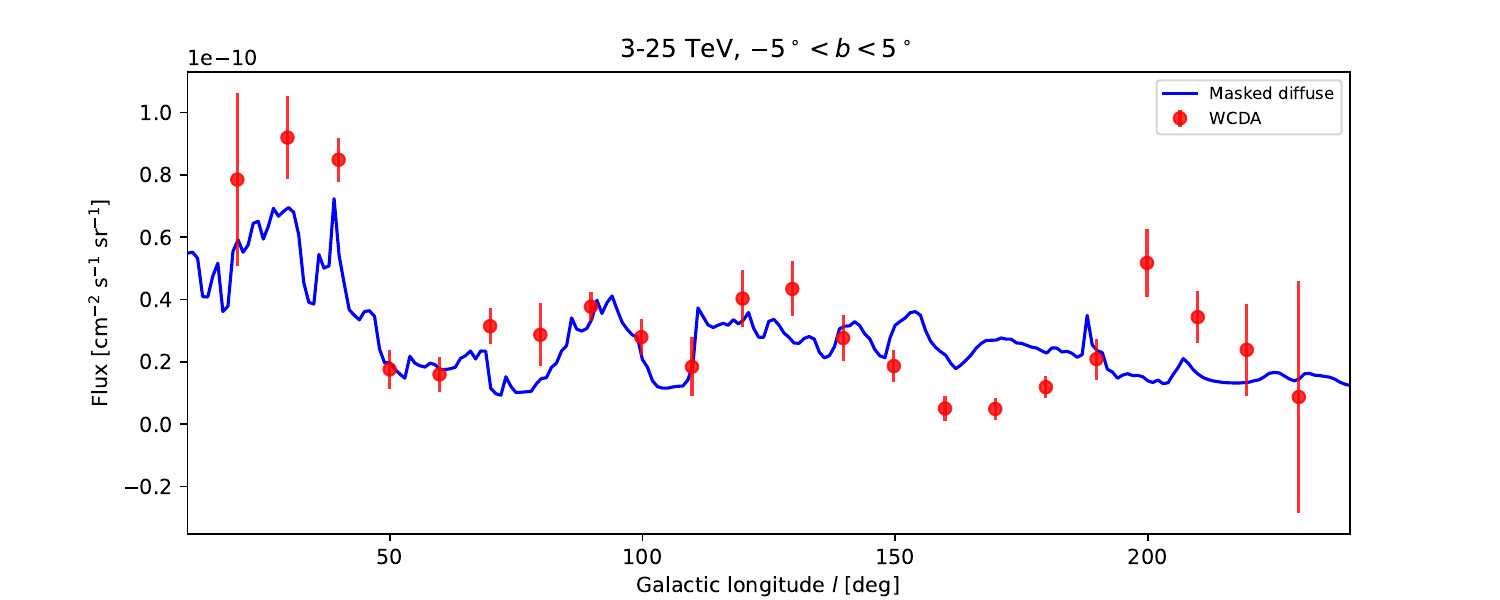}
    \caption{The masked diffuse gamma-ray flux model (blue lines) in $b<|5|^{\circ}$ region, compared to LHAASO WCDA measurements~\cite{LHAASO:2024lnz} in the energy range 3--25\,TeV, shown by red data points.}
    \label{fig:diffuse_lon}
\end{figure}

Fitting separately the inner and outer Galaxy spectra, one finds that the slopes and break rigidities of the CR spectrum in the two regions agree at the $2\sigma$ level. However, we cannot rule out the possibility that the CR spectrum in the inner Galaxy is harder than in the outer Galaxy. The break rigidities in the two regions are consistent with each other. In Fig~\ref{fig:diffuse_lon}, we present the diffuse \gr~flux with the LHAASO mask as a function of Galactic longitude compared to the LHAASO result~\cite{LHAASO:2024lnz} in energy range 3--25\,TeV. 

Adding the cumulative resolved source flux and the isotropic diffuse emission to the unmasked diffuse emission flux, we obtain the model for the total flux.  Brown lines in Fig. \ref{fig:gamma} show the total flux
contributed by isolated sources and the violet line the flux
of the isotropic diffuse background derived by the Fermi-LAT collaboration~\cite{2012ApJ...750....3A}.

%%%%

%%%%%%%%%%%%%%%%%%%%%%%%%%%%%%%%%%
\begin{figure}
    \centering
    \includegraphics[width=\linewidth]{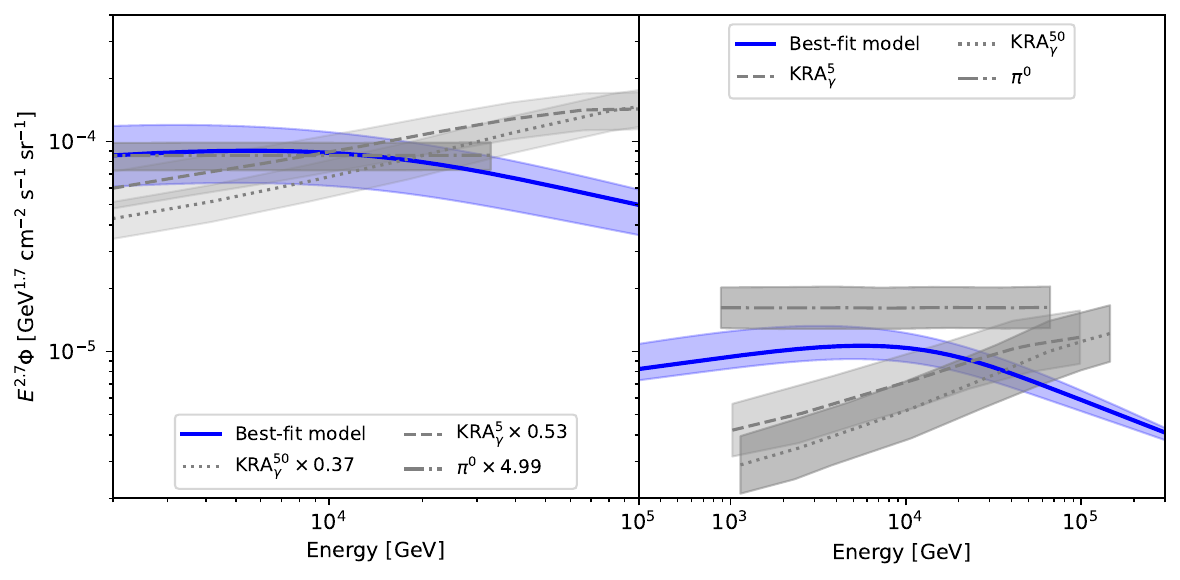}

    \caption{Neutrino flux model estimate (blue line) with uncertainty band (blue shading), compared to the IceCube Galactic neutrino flux estimates \cite{IceCube:2023ame,IceCube:2026plr} two different sky regions. The left panel shows the inner Galaxy all-flavor neutrino flux ($|b| < 15^\circ, l<| 20^\circ |$) from IceCube~\cite{IceCube:2026plr}. The right panel shows the full sky all-flavor neutrino flux from the IceCube data~\cite{IceCube:2023ame}. The gray bands show the spread of the flux estimates in different templates for the Galactic neutrino signal, as described in the figure legend.}
    \label{fig:nu}
\end{figure}
%%%%%%%%%%%%%%%%%%%%%%%%%%%%%%%%%%

In Fig.~\ref{fig:nu}, we compare the neutrino flux
predicted by our global CR model to the diffuse neutrino flux measured
by IceCube in two different sky regions. The model correctly reproduces the measured neutrino flux normalization, within measurement and modeling uncertainties, both for the inner galaxy and all sky. 

\begin{figure}
    \centering
    \includegraphics[width=0.9\linewidth]{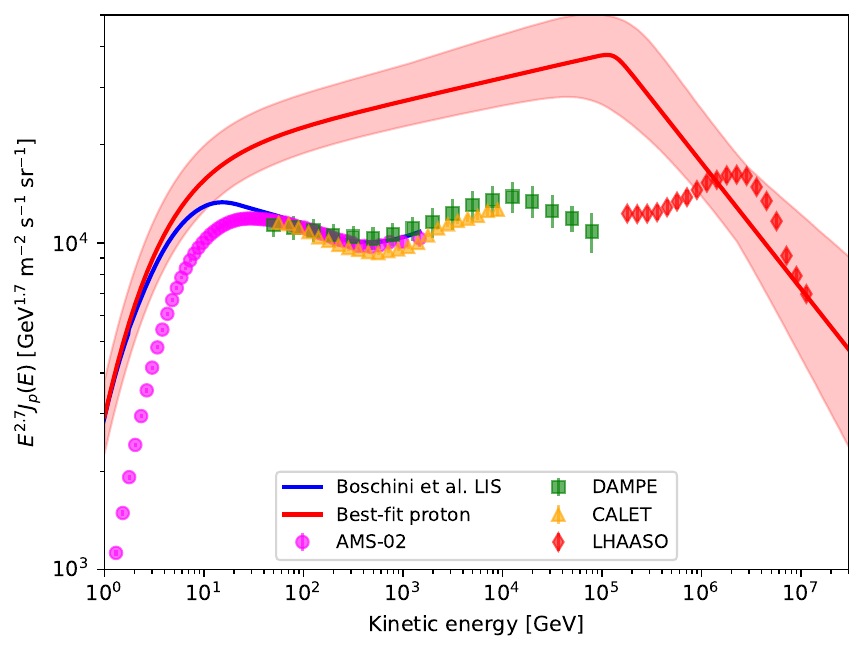}
    \caption{Model expectation for the average Galactic CR proton flux at the location of the Sun  compared to the locally measured proton spectrum. The solid line assumes a nuclear enhancement factor of 1.9, the red shaded band contain the spread from using different radial profiles and the range varying the nuclear enhancement factor from 1.6 to 2.2. The data are from AMS-02~\cite{AMS02_light}, DAMPE~\cite{DAMPE_protons}, CALET~\cite{CALET_protons} and LHAASO~\cite{LHAASO:2025byy}. The blue line is the analytical interstellar spectrum from~\cite{Boschini:2020jty}. }
    \label{fig:local_p_compare}
\end{figure}

In Fig.~\ref{fig:local_p_compare}, we show the Galactic disk average proton spectrum, with normalization at the location of the solar system suggested by the \gr\ data fit and calculated assuming a constant nuclear enhancement factor of 1.9.  We compare this average spectrum with the locally measured CR proton data.  

%%%%%%%%%%%%%%%%%%%%%%%%%%%%%%
%%%%%%%%%%%%%%%%%%%%%%%%%%%%%%

%%%%%%%%%%%%%%%%%%%%%%%%%%%%%%%%%%%%%%%%%%%%%%%%%%%%%%%%%%%%%%%%%%%%%%%%%%%%%%%
\section{Discussion}

The analysis of the diffuse \gr\ and neutrino Galactic emission presented above shows that the data are broadly consistent with our simple model for the CR distribution in the Galaxy, with a universal CR spectrum given by a broken power law with the low-energy slope $\Gamma_1\simeq 2.6$ and a high-rigidity break  at $\R_{br}\simeq 0.2$\,PV. From Fig. \ref{fig:local_p_compare} one can see that this spectrum is harder than the locally observed CR spectrum in a broad energy range from 10~GeV up to 100~TeV. The average spectrum has an analogue of the locally observed knee, but at an order-of-magnitude lower rigidity. 

Within the model of CR propagation with slow diffusion in the Galactic disk and faster escape in the halo from Refs.~\cite{prl,secondaries}, these differences are readily explainable. In this model, the local measurements do not represent the average Galactic CR spectrum, because they are dominated by the contributions from a small number of CR injection episodes from recently active sources in our local neighborhood. The peculiarities of the spectra of the local CR flux components are attributed to the features intrinsic to these local sources and they are determined by the source parameters, such as their distance, age, and the injected nuclear composition.  These peculiarities are washed out in the average Galactic CR spectrum. 

The model predictions for the neutrino spectrum shown in Fig. \ref{fig:nu} are consistent with the IceCube measurements of the neutrino flux, without any renormalization or fine tuning. Our estimate of the diffuse Galactic neutrino flux can be  compared to few other recent calculations of this quantity which are all based on an extrapolation of the locally measured CR flux. The result from Ref.~\cite{Marinos:2025ddy} under-predict the IceCube data by a factor of $\simeq 4$. A somewhat smaller deficit, $\simeq 3$, is predicted in the CRINGE model from Ref.~\cite{Schwefer:2022zly}. Within these two models, isolated hadronic sources (not resolved by IceCube) have to contribute a large fraction of the diffuse Galactic plane emission. CRs residing close to those sources would constitute an additional CR population that we count as part of the average Galactic CR population.  In contrast, the updated KRA$_\gamma$ models introduced in Ref.~\cite{DeLaTorreLuque:2025zsv} reproduce well the magnitude of the measured diffuse Galactic neutrino flux, however at the price of using a proton spectrum not identical to the local CR spectrum. In these models, the CR spectrum changes as function Galactic radius. We do not consider this possibility in our analysis because the \gr\ data we consider are not sensitive to the detailed radial dependence of the average CR spectrum, as we only consider two regions: the inner and the outer Galactic plane. 

Fig. \ref{fig:nu} shows that the 0.2\,PeV analogue of the knee in the average Galactic CR spectrum (visible in Fig. \ref{fig:local_p_compare}) results in a pronounced break in the neutrino spectrum at $\simeq 10$\,TeV. This break should be detectable in the neutrino data. None of the previous analyses of IceCube data has considered this possibility before, this is why such a break is not visible in the IceCube data representation in  Fig.~\ref{fig:nu}. However, the total astrophysical neutrino spectrum~\cite{IceCube:2025tgp} shows an evidence for a break below $\sim 30$\,TeV. This break can possibly be related to the analogue of the knee feature in the global Galactic CR spectrum derived from the gamma-ray data analysis reported above. 

The rigidity of the break of the global CR spectrum is much lower than the rigidity of the knee of the local CR spectrum. This lower rigidity break most probably represents the cut-off "typical" for the dominant Galactic CR population. It is often conjectured that supernova remnants typically accelerate CRs up to $\sim 0.1$\,PeV energy rather than to the energy of the locally observed knee~\cite{1983A&A...125..249L}. The slope of the average power law above this break can be formed by a power-law distribution of the maximal rigidity of individual sources~\cite{Kachelriess:2005xh}. 

Our fitting of the diffuse \gr\ spectra in the inner and outer Galactic plane region (see Fig. \ref{fig:gamma}) shows that conventional fit for  the diffuse emission components provides an acceptable description of the data. Note that  contrary to the  analysis of Ref.~\cite{Zhang:2023ajh} used for the interpretation of the LHAASO data in Ref.~\cite{LHAASO:2024lnz}, we do not find evidence for a contribution from a population of unresolved low-surface brightness sources in the TeV energy range. This is explained by the differences in the assumed shapes of the CR spectrum.  The analysis of \cite{Zhang:2023ajh} assumes that the locally measured CR spectrum, with all its features, is identical to the average Galactic CR spectrum. Our analysis does not rely on such an assumption. Our best-fit Galactic CR spectrum has a factor of three higher flux in 10-100\,TeV range, compared to the local CR spectrum (see Fig. \ref{fig:local_p_compare}). This leads to higher pion decay \gr\ flux in the TeV range, effectively removing the need for the hypothetical unresolved source component that was designed to fill the gap between the diffuse flux measurements and the model based on the local CR spectrum. Another difference of our modeling  is that we include the contribution from electrons that was not explicitly modeled in Refs.~\cite{Zhang:2023ajh,LHAASO:2024lnz}. Our fit favors an extension of the electron spectrum to somewhat higher energies compared to the local electron flux (10\,TeV instead of 1\,TeV). This leads to stronger inverse Compton emission in the TeV energy range (see the top panel of Fig.~\ref{fig:gamma}). This further reduces the evidence for the existence of an unresolved low-surface brightness source population contributing to the TeV \gr\ flux. 

The model for the CR distribution in the Galactic disk considered in our analysis is certainly still a toy model that adopts a simplifying assumption of a constant average Galactic CR spectrum across the entire Galactic disk, from the center of the Galaxy up to its periphery. Within the model of CR propagation with slow diffusion in the Galactic disk, the CR diffusion coefficient is determined by the turbulence properties of the interstellar turbulence and by the geometry of the regular and turbulent components of Galactic magnetic field \cite{prl,secondaries}. In this sense, the diffusion coefficient is generically expected to be spatially variable. As a result, the CR spectrum averaged over different parts of the Galactic disk is also expected to vary even if the average injection spectrum from CR source population is universal and does not change across the Galactic disk. Moreover, the use of the average CR spectrum for the calculation of the diffuse emission flux is only valid if a large enough number of sources contributes to the flux over a given line-of-sight. Within the slow Galactic disk diffusion model of CR propagation~\cite{prl,secondaries}, this assumption may be not valid along certain range of directions around Galactic anti-center, where the star formation rate drops and single sources may provide dominant contributions to the overall diffuse flux. This effect may be already visible in Fig. \ref{fig:diffuse_lon} where one can notice discrepancies in the expected and observed \gr\ flux in the Galactic longitude range $150^\circ<l<210^\circ$. We expect that refinements of the simplistic model developed above will be needed as soon as more detailed mapping of Galactic diffuse \gr\ and neutrino emission will become available.

\section*{Acknowledgements}

This work is partially supported by LabEX UnivEarthS grant.

\bibliography{refs}

\end{document}